\documentclass[letterpaper,twocolumn,10pt]{article}
\usepackage{usenix,epsfig,endnotes}
\usepackage{tabularx}
\usepackage{amsmath,amssymb}
\usepackage{booktabs}
\usepackage{graphicx}
\usepackage{enumitem}
\usepackage{pifont}
\usepackage{xspace}
\newcommand{\sys}{\textsc{Alice}\xspace}
\usepackage{booktabs}

\usepackage{seqsplit}

\usepackage{booktabs}
\usepackage{threeparttable}

\usepackage{tikz}

\newcommand{\blackcircle}[1]{%
  \tikz[baseline=(char.base)]{%
    \node[circle, 
          fill=black,           
          text=white,           
          inner sep=0.5pt,      
          minimum size=0.8em,   
          font=\bfseries\sffamily\small] (char) {#1};%
  }%
}

\begin{document}

\date{}


\title{\Large \bf All for One, One for All: A Data-Plane Architecture Bridging Per-Packet and Collective Execution for In-Network Aggregation}

\author{%
  {\normalfont
   Yuanfeng Chen$^{1}$\quad Chengxin Liu$^{1}$\quad
   Yuanhang Gao$^{1}$\quad Hongjia Chen$^{1}$\quad
   Yitao Yuan$^{2}$ \quad Junkai Chen$^{2}$}\\[0.12em]
  {\normalfont
   Ruizhe Zhou$^{2}$\quad Junjie Wang$^{3}$\quad
   Wei Chen$^{1}$\quad Jinshu Su$^{1}$\quad
   Wenfei Wu$^{2}$\quad Xiangrui Yang$^{1,}$%
   \thanks{Corresponding author: yangxiangrui11@nudt.edu.cn}}\\[0.45em]
  {\itshape
   $^{1}$National University of Defense Technology\quad
   $^{2}$Peking University\quad
   $^{3}$Centec Communications}%
}
\maketitle

\thispagestyle{empty}

\subsection*{Abstract}

In-network aggregation (INA) accelerates distributed AI training and serving by offloading collective communication to high-speed switch ASICs. Existing INA-capable switches remain fundamentally packet-oriented, organizing execution around individual packets even though collective progress and state span multiple arrivals. This mismatch restricts support for diverse collectives and numeric formats and can require packet recirculation or additional per-packet control overhead. We present \sys{}, a collective-centric data-plane architecture that decouples collective execution from per-packet pipeline stages while retaining packets as the units of arrival and control. \sys{} interprets each arrival from its collective context and region state, coordinates shared state at aggregation-region granularity, and maps heterogeneous collective requirements onto a common vector and memory substrate.

We prototype \sys{} on a Xilinx UltraScale+ VU13P FPGA, achieving 119.54~Gb/s of aggregate AllReduce throughput. Across SwitchML, ATP, and EPIC-II, \sys{} supports 2~KB aggregation payloads without recirculation. At 1~GHz, our 2048-bit design sustains 94.8~Gb/s per 100~GbE worker on 256~MB messages, $1.42$--$1.57\times$ Tofino's throughput with 256~B payloads. For tensor-parallel Llama~2 7B, \sys{} yields a $1.48\times$ training-step speedup over an ideal line-rate Ring. Integrating \sys{} into a five-stage RMT datapath in the ASAP7 7-nm PDK adds 17.30~mm$^2$ of mapped area. Aggregation SRAM accounts for 86.2\% of this increase, while SIMD logic shared across jobs accounts for only 0.6\%. At an assumed SRAM density of 20~Mb/mm$^2$, the incremental area falls to 2.92~mm$^2$.

\section{Introduction}
\label{sec:introduction}

Collective communication is a fundamental building block for scaling modern machine learning (ML) systems~\cite{zheng2022alpa,shah2023taccl}. In large-model training and serving clusters, collective traffic is a first-order workload rather than a background flow, and the efficiency of exchanging and combining model updates increasingly determines how effectively additional compute translates into end-to-end training throughput~\cite{jiang2024megascale,xu2025autoccl, warraich2025optireduce,zhao2026forestcoll,gangidi2024rdma}. In-network aggregation (INA) reduces this communication cost by moving part of collective execution into the network, allowing intermediate devices to combine contributions before forwarding partial or final results~\cite{sapio2021switchml,lao2021atp,gebara2021panama,li2025accelerating}.

Prior work has demonstrated INA on three classes of data-plane hardware. On programmable switch ASICs, RMT-based designs~\cite{bosshart2013rmt} map INA onto the match-action stages and stateful resources of the pipeline~\cite{wang2022menshen,shashidhara2026presto,liu2026hyna}, enabling deployment on commercial hardware such as Tofino~\cite{sapio2021switchml,lao2021atp,yuan2022fpisa, he2023ask,yuan2026epic,xu2026accelerating}. Threaded packet processors such as Trio instead execute aggregation with programmable packet-processing threads backed by shared memory~\cite{yang2022trio,desensi2021flare,xu2025state}. FPGA-based designs build dedicated aggregation engines that specialize payload computation and integrate transport processing~\cite{gebara2021panama,chen2024optimusprime,liu2023innetwork}. Together, these systems establish the feasibility of performing collective aggregation inside the network.

Despite these differences, existing data planes still organize execution around individual packet arrivals~\cite{wang2022menshen,yuan2022fpisa,liu2023innetwork,swamy2022taurus,yang2022trio,gebara2021panama}. INA, however, shifts substantial processing to packet payloads, while contributions arriving across multiple packets jointly advance collective progress~\cite{lao2021atp,he2023ask,yuan2026epic,lerner2024rethinking}. This mismatch places concrete constraints on INA execution: payload computation scales with payload length, while packet-oriented data planes provide only bounded processing resources for each packet~\cite{sapio2021switchml,yuan2022fpisa}. Aggregate updates and contribution state must remain consistent across packet arrivals even when data and control updates complete at different times~\cite{yang2022trio}. Heterogeneous collective requirements further expose the rigidity of fixed execution primitives: when a collective cannot be expressed directly by the capabilities of the target data plane, its execution must be decomposed or the datapath itself reorganized around those constraints~\cite{swamy2022taurus, chen2024optimusprime}. Provisioning more of the same resources does not remove this mismatch. Recirculation and additional physical pipelines trade internal bandwidth and latency for payload capacity~\cite{sapio2021switchml}. These constraints share a single root cause: packet-oriented data planes lack an explicit representation of collective execution, so each of them must be worked around through per-packet mechanisms. This mismatch is no longer only a research concern. The Ultra Ethernet Consortium (UEC) is extending its Ultra Ethernet Transport (UET) toward in-network collective operations~\cite{uec2026spec,hoefler2025ultra,uec2025vision}, and open scale-up fabrics such as Huawei's UnifiedBus (UB) already define collective-offload semantics at SuperPoD scale~\cite{ub2025base}; These developments make an increasingly important architectural question concrete: how should a switch data plane organize collective execution while preserving high-speed packet forwarding?

To address this mismatch, we present \sys \footnote{The name \sys{} pays tribute to
Randy Pausch and the original Alice project.}, a collective-centric data-plane architecture for in-network aggregation. \sys retains packets as the units of arrival and control while making collective execution explicit in the data plane. \sys realizes this through three mechanisms---\emph{progress-directed collective execution}, \emph{region-centric state coordination}, and \emph{hierarchical vector execution}---which together make collective computation and state explicit without disturbing the packet-processing path that high-speed forwarding requires. Because \sys targets switch ASICs for model collectives rather than general-purpose forwarding, it deliberately spends chip area on payload processing---area that a conventional forwarding chip would instead reserve for ports, buffers, and forwarding tables---and this investment pays for itself whenever it removes communication from the critical path (\S\ref{sec:evaluation}).

\begin{figure*}[t]
    \centering
    \includegraphics[width=\linewidth]{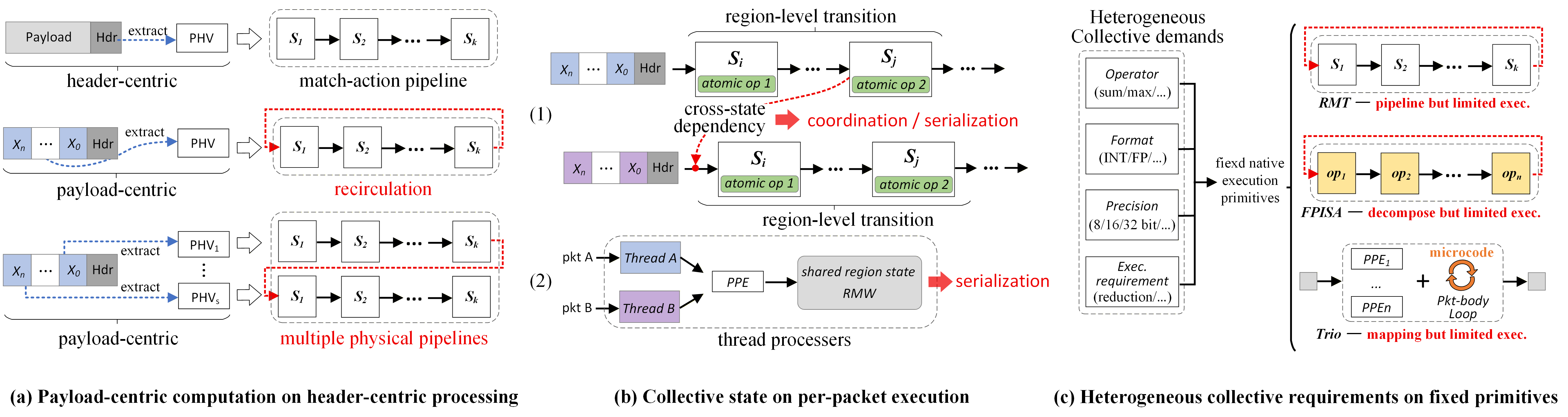}
    \caption{Architectural limitations of existing data planes for INA. (a) Payload computation scales with payload length, while an RMT pipeline provides bounded resources within a single pass; larger payload therefore requires recirculation or additional physical pipelines. (b) Collective state evolves across packets: RMT must coordinate dependencies across stage-local atomic operations, while threaded processors still require serialization for conflicting accesses to shared aggregation state. (c) Heterogeneous collective requirements must be expressed using a fixed set of target execution primitives; unsupported requirements therefore require decomposition across available primitives or reorganization of
    the datapath.}
    \label{fig:gap}
\end{figure*}

This paper makes the following contributions:

\begin{itemize}[leftmargin=*, topsep=2pt, itemsep=3pt, parsep=0pt, partopsep=0pt]

\item \textbf{The mismatch between per-packet execution and collective progress.} We identify that existing data planes process each arrival as an independent unit, whereas INA computation and state span packets within a collective. This mismatch, rather than any individual collective operation, is what limits INA on current data planes and motivates representing collective execution explicitly.

\item \textbf{A collective-centric data-plane architecture and prototype.} We present \sys, a collective-centric data-plane architecture that retains packets as the units of arrival and control while making collective execution explicit through three mechanisms: \emph{progress-directed collective execution}, \emph{region-centric state coordination}, and \emph{hierarchical vector execution}. We implement \sys{} as a four-port 100~GbE switch prototype on a Xilinx UltraScale+ VU13P FPGA, integrating a programmable RMT pipeline with end-to-end RoCEv2 collective execution. The prototype validates nine collective configurations with commodity NICs and achieves an aggregate AllReduce throughput of 119.54~Gb/s.

\item \textbf{Performance, scalability, and ASIC feasibility.} We show that \sys{} scales collective execution to near line rate while preserving conventional forwarding and practical ASIC integration. At 1~GHz, a 2048-bit \sys{} datapath sustains 740.44~Gb/s of aggregate AllReduce throughput on eight 100~GbE links and maintains over 99.9\% of per-worker throughput from two to eight workers across SwitchML, ATP, and EPIC-II. \sys{} yields a $1.48\times$ training-step speedup over an ideal line-rate Ring on Llama~2 7B. Under rate-limited mixed workloads, conventional traffic retains 99.90--99.99\% of its standalone throughput. In the ASAP7 7-nm PDK, integrating \sys{} into RMT datapath adds 17.30~mm$^2$ of mapped area, or 2.92~mm$^2$ at 20~Mb/mm$^2$ SRAM density. Its 2048-bit SIMD execution backend closes timing at 1~GHz after placement and routing.

\end{itemize}

\section{Background}
\label{sec:background}

\subsection{In-Network Aggregation}

In-network aggregation (INA) allows network devices to execute part of a collective rather than serving only as a communication substrate between endpoints~\cite{sapio2021switchml,lao2021atp,liu2023innetwork}. In a reduction-based collective such as \textit{AllReduce}, intermediate devices can combine contributions corresponding to the same portion of the collective before forwarding the resulting partial aggregate ~\cite{yang2022trio,yuan2026epic}. Supporting this execution therefore requires the data plane to identify both the active collective to which a contribution belongs and the portion of collective data whose aggregate and progress it updates~\cite{liu2023innetwork}.

We refer to these two scopes as a \emph{collective instance} and an
\emph{aggregation region}. A \emph{collective instance} represents one
active execution of a collective in the data plane, while an
\emph{aggregation region} defines the scope within that instance over which
contributions are combined and aggregation state is maintained. Each region
maintains a partial aggregate together with the contribution state needed to
determine completion. A region may remain active after all required
contributions have arrived, since aggregate updates may still be completing
or the resulting aggregate may still be needed for transmission or
retransmission~\cite{yuan2026epic}.

\subsection{Data-Plane Architectures}
\label{sec:execution-models}

Prior INA systems have been realized on different programmable data-plane architectures, including pipeline-based programmable switches~\cite{sapio2021switchml,lao2021atp,yuan2022fpisa,yuan2026epic,swamy2022taurus} and processor-oriented data planes~\cite{yang2022trio,desensi2021flare}. We focus on two representative execution models that have been used for INA: RMT pipelines and threaded packet processors.

\textit{RMT Pipelines.} RMT achieves line-rate packet processing by spatially mapping packet-processing logic onto a feed-forward pipeline of match-action stages ~\cite{bosshart2013rmt,feng2022enabling,xing2022flexcore,wang2022menshen}. After parsing, packet fields and metadata are carried in a packet header vector (PHV), and each stage applies match-action and stateful operations using stage-local resources~\cite{hogan2022p4all}. Different packets can occupy different stages concurrently, providing packet-level pipeline parallelism and thereby sustaining line-rate throughput~\cite{wang2022menshen}.

\textit{Threaded Packet Processors.} Threaded packet processors instead execute packet-processing programs on a pool of programmable processing engines~\cite{chen2024optimusprime}. In Trio, packets are dispatched to Packet Processing Engines (PPEs), where packet-processing threads execute programmable instructions and access packet data and shared state~\cite{yang2022trio}. Compute and memory resources are time-multiplexed across multiple packet threads, allowing more flexible control flow and state access than a feed-forward RMT pipeline. Execution nevertheless remains organized around individual packet threads.

\subsection{Architectural Limitations for INA}
\label{sec:ina_challenges}

Although existing data-plane architectures have demonstrated the feasibility of INA, their execution resources remain organized around individual packets, while collective computation and state span multiple arrivals. This mismatch creates three architectural limitations, as illustrated in Figure~\ref{fig:gap}.

\textbf{1) Payload-centric computation on header-centric processing.} INA makes packet payloads the primary object of computation, whereas RMT pipelines are organized primarily around header and metadata processing. Payload aggregation must make the relevant payload values available in the bounded PHV and map their operations onto limited stage resources. Processing more payload elements therefore consumes additional PHV space, arithmetic operations, and stateful accesses. Once these demands exceed the per-pass budget, implementations must process smaller payload blocks or use recirculation or additional physical pipelines~\cite{sapio2021switchml,yuan2022fpisa}. SwitchML illustrates this trade-off: its 256-element configuration uses all four physical pipelines with packet recirculation, consuming additional internal bandwidth and increasing processing latency~\cite{sapio2021switchml}.

\textbf{2) Collective state on per-packet execution.} INA must coordinate a region's partial aggregate with the control state that records contribution progress and completion. The arrival of the last required contribution does not imply completion if earlier aggregate updates are still outstanding, and a region cannot be safely reused while its result is still needed. RMT pipelines provide stage-local atomic state operations, but dependencies across these operations must follow the feed-forward pipeline order~\cite{bosshart2013rmt,wang2022menshen,shrivastav2022mp5, shashidhara2026presto,sivaraman2016packet}. When a region-level transition requires a decision to depend on a state update performed later in the pipeline, single-pass execution cannot express this dependency directly, requiring an additional pass or explicit coordination. Threaded processors such as Trio relax the feed-forward ordering constraint, but conflicting updates to the same shared aggregation state are serialized to preserve consistency, limiting parallelism under contention~\cite{yang2022trio}.

\textbf{3) Heterogeneous collective requirements on fixed execution primitives.} Collective operations can impose different requirements on computation, data representation, memory access, and execution sequencing, while existing data planes expose a fixed set of execution primitives. Requirements that match native primitives can be mapped directly, whereas non-native requirements must be decomposed or reorganized around the target's pipeline or instruction model~\cite{yuan2022fpisa,yang2022trio,swamy2022taurus, chen2024optimusprime}. As a result, differences among collective operations propagate into target-specific execution mappings, increasing implementation complexity and making support for new collective requirements dependent on the capabilities of the underlying architecture.

\begin{figure*}[htbp]
  \centering
  \includegraphics[width=\linewidth]{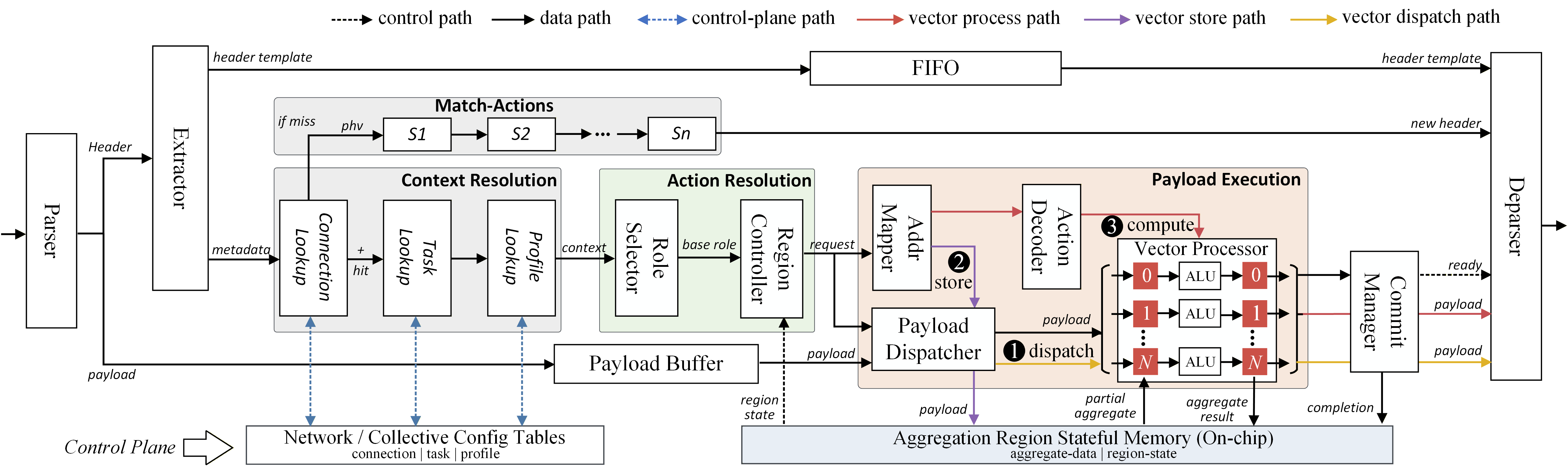}
  \caption{Overview of \sys. Conventional packets remain on the forwarding path, while collective packets resolve a base role and an effective action from their collective context and current aggregation-region state. Dispatch, store, and compute share common payload buffering and steering while invoking only the resources required by each action. A contribution is committed only after its corresponding data update completes.}
  \label{fig:overview}
\end{figure*}

Taken together, these limitations stem from the same mismatch: existing data planes organize execution around individual packets, whereas INA computation and state evolve across packet arrivals as part of a collective. This motivates a data-plane organization that retains packet-oriented arrival and control while explicitly supporting collective execution.

\section{Design}
\label{sec:design}

\subsection{Principles}
\label{sec:alice_principle}

To overcome these limitations, \sys{} retains pipelined packet processing rather than replacing it. Spatially mapping processing stages and overlapping packets across them is what sustains line-rate throughput with bounded per-stage resources; abandoning this organization would jeopardize conventional forwarding. The core challenge is therefore to carry collective payload work without inflating the per-packet pipeline. To bridge per-packet processing and collective execution, \sys{} adopts three design principles that address the limitations in~\S\ref{sec:ina_challenges} in turn:

\textit{1) Isolate packet-header control from payload execution.} Header/control processing should determine what collective work a packet requires, but should not participate in how that payload work is executed. Conversely, payload computation should proceed according to its own execution requirements without expanding or blocking the packet-control path.

\textit{2) Align collective progress with region-state transitions.} Collective progress should be driven by a consistent view of the corresponding aggregation-region state. As contributions are pipelined, control progress and region-state updates must remain logically consistent even when the state update is implemented through multiple hardware operations.

\textit{3) Make collective demands declarative, not structural.} Different operators, data formats, precisions, and execution requirements should be expressed declaratively against a shared execution backend. Changes supported by the existing backend should only require a different execution description, while new capabilities should be added locally without changing the overall packet-processing datapath.

Guided by these principles, this section presents the design of \sys and explains how its design features bridge per-packet processing and collective execution. In \S\ref{sec:alice_architecture}, we present the overall architecture and describe how packet processing, collective progress, and payload execution are organized in the data plane. In \S\ref{sec:alice_feature}, we then introduce the key design features that realize this organization.

\subsection{\sys Architecture}
\label{sec:alice_architecture}

Figure~\ref{fig:overview} shows the overall architecture of \sys. \sys preserves conventional packet forwarding path while organizing collective processing as an explicit execution path. The two paths share packet parsing and output reconstruction, but collective packets additionally resolve their collective context and access the data and state maintained for the target aggregation region. Packets thus remain the unit of arrival and control, while collective execution coordinates the data and state shared across packet arrivals.

\textit{\textbf{Ingress and context resolution.}} \sys carries collective traffic over RoCEv2 and operates directly on the standard RDMA packet format. At ingress, the parser extracts the header information required for forwarding and collective lookup, retains the context needed for later packet reconstruction, and directs the payload into a streaming buffer. A connection lookup determines whether the packet belongs to a configured collective connection; otherwise, the packet remains on the conventional forwarding path. For a collective hit, the task and profile configuration resolve the corresponding collective instance, worker, execution profile, and base processing role.

\textit{\textbf{Action resolution.}} The \textit{region controller} combines the resolved base role with the current state of the target aggregation region to derive the effective action, and releases the request once its required data dependencies and execution resources are available. What the region state contributes to this decision is the subject of \S\ref{sec:alice_feature}.

\textit{\textbf{Payload execution.}} Requests that consume the incoming payload use one of three primary data paths. As illustrated in Figure~\ref{fig:overview}, the \textit{dispatch} path (\blackcircle{1}) resolves the destination and forwards the buffered payload; the \textit{store} path (\blackcircle{2}) places the payload at the corresponding location in the aggregation region; and the \textit{vector-processing} path (\blackcircle{3}) combines the payload with the current aggregate and writes the updated value back. For memory-backed actions, the \textit{address mapper} derives the required region location from the collective context and data layout. Dispatch instead resolves its egress destination independently of region addressing.

The vector path preserves a common word interface across the payload stream, aggregate storage, and execution backend, allowing corresponding payload and aggregate words to enter execution directly at word granularity. The detailed lane organization and numeric-format mappings are described in \S\ref{sec:implementation}. Actions that do not require the incoming payload either terminate in the control path or obtain their output from data already retained in the aggregation region.

\textit{\textbf{Commit and egress.}} After a store or vector operation completes, its completion is returned to the region controller before the corresponding collective state is advanced. The commit manager records the contribution and completion update only after the required data operation has finished, keeping the control state consistent with the data stored in the region. At egress, the deparser reconstructs the packet using the retained header context and the selected output payload, which may come directly from the input stream or from data retained in the aggregation region. The reconstructed packet then enters the shared switch egress pipeline for forwarding and transmission.

\subsection{\sys Features}
\label{sec:alice_feature}

We next describe the three design features that shape collective execution in \sys. Each feature realizes the corresponding principle.

\textbf{F1) Progress-Directed Collective Execution.} Does every collective packet arrival need payload processing? Actually, the required processing changes as the target aggregation region progresses.  During a reduction, for example, a newly accepted contribution updates the partial aggregate and contribution state without producing an output packet. If the same contribution has already been accepted, the packet can terminate after the state check without processing its payload. Once all required contributions have committed and the aggregate is ready, result forwarding or retransmission instead reads the retained aggregate without performing another aggregate update. Forcing these cases through the same execution sequence would couple packets that require only a state check or result forwarding to aggregate-update resources and ordering constraints they do not need.

\sys therefore separates deciding how a request should be handled from executing its payload. The resolved collective context identifies the request's \textit{base role} and target aggregation region, while the \textit{region controller} combines this role with the current region state to determine how the request should proceed. For requests that consume the incoming payload, \sys organizes execution according to how the payload interacts with collective data. \textit{Dispatch} forwards the payload without modifying region data; \textit{store} places the payload into the region without transforming it; and \textit{compute} combines the payload with existing region data and writes the resulting aggregate back. Because each mode maps to a distinct kind of payload operation, a request invokes only the resources its operation requires. Requests that do not need the incoming payload remain outside these paths: duplicates terminate after the state check, while result retrieval reads retained region data and reuses the forwarding path.

This decomposition separates logical execution from resource organization. Dispatch and result retrieval reuse the forwarding path, store and compute share region access, and only compute enters the shared vector-processing path. Even within the RMT pipeline that \sys retains, this organization avoids routing simple forwarding or placement through the arithmetic resources required for aggregate computation. \sys thus adapts the work performed for each arrival as the collective progresses without provisioning a separate datapath for every protocol state. Concurrent arrivals still require a consistent view of the aggregation region, which motivates region-centric state coordination.

\begin{figure}[t]
\centering
\includegraphics[width=\linewidth]{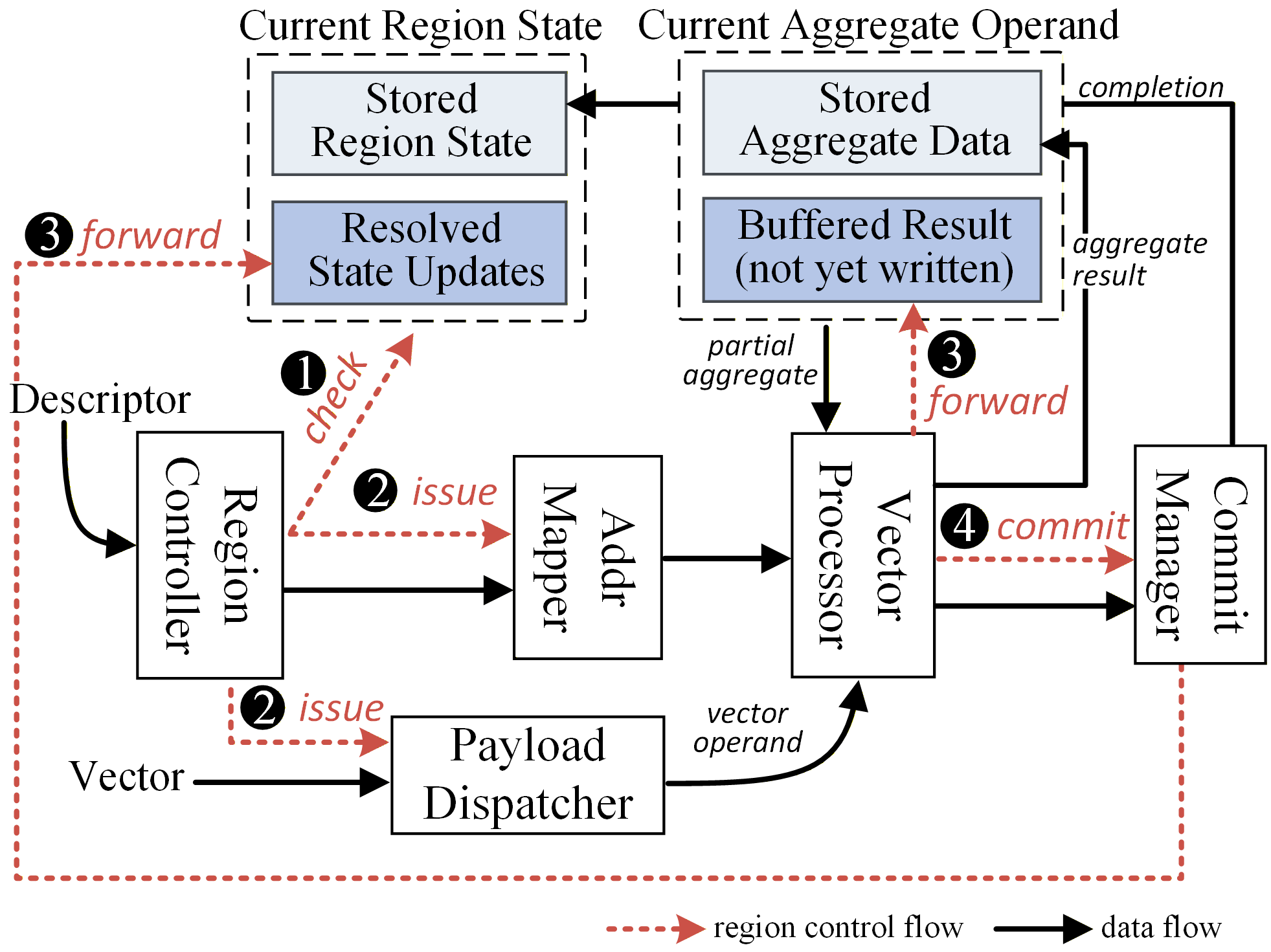}
\vspace{-0.6cm}
\caption{Region-centric state coordination in \sys. The region controller checks each incoming contribution against the current region state, and vector processing can reuse a buffered aggregate result from an earlier one. The commit manager completes each contribution only after its data writes finish.}
\label{fig:region-coordination}
\end{figure}

\textbf{F2) Region-Centric State Coordination.} 
Within an aggregation region, \sys does not require every control-state update to reach memory before it can be observed by later contributions. As shown in Figure~\ref{fig:region-coordination}, the \textit{region controller} checks each contribution against the latest effective region state, combining the stored state with more recent resolved updates that have not yet been written back. Once a contribution is accepted, its updated control state is recorded so that later arrivals observe it immediately, even before the corresponding state write reaches memory.

After this check, the resolved request is issued when its required data dependency and execution resource are available. Requests whose dependencies are already satisfied can proceed immediately, while a contribution that depends on an earlier aggregate update waits until that update has completed. The request therefore does not need to repeat the region-state check while waiting for execution.

Acceptance does not imply completion. A contribution remains incomplete until all of its required data writes have finished. \sys preserves the order of conflicting writes and tracks their completion by contribution. The \textit{commit manager} commits a contribution only after all of its required writes complete; the collective result becomes ready only after all required contributions have committed.

Result readiness does not imply region reuse. Once the result is ready, \sys retains the aggregate and the corresponding region state while they may still be required for result forwarding or retransmission. Only after the required result transmissions and acknowledgments complete does \sys reclaim the region and advance its generation, preventing delayed packets from the previous instance from modifying the reused region.

The aggregation region also serves as the unit of ownership for parallel execution: independent regions can be assigned to different processing units, while all contributions to the same region remain on the same unit (\S\ref{sec:implementation}). Region state can thus be coordinated without cross-region interference. A second source of heterogeneity nevertheless remains in the payload operations themselves, whose operators, formats, and precisions differ across collectives; accommodating them within one shared vector path motivates hierarchical vector execution.

\textbf{F3) Hierarchical Vector Execution.} Collective operations can impose different execution requirements on the same payload stream. Depending on the operator, data format, and accumulation semantics, a payload beat may require different numbers or sequences of vector operations, as well as different aggregate-access, conversion, and alignment steps. Encoding these differences directly in the packet-processing datapath would couple its structure to the execution details of each supported operation. \sys instead separates collective semantics from vector execution through a common command interface: the \textit{action decoder} translates the resolved execution profile into the commands required by a common vector execution backend, while the surrounding datapath remains unchanged.

For requests assigned to the vector-processing path, the control plane binds each task to an execution profile specifying its operator, input and accumulator formats, and command expansion. The resolved profile is carried with the request to the \textit{action decoder}, which expands each payload beat into one or more vector commands. Each command identifies the operation to perform, the portion and format of the payload to consume, and the target aggregate location.

This command expansion captures execution heterogeneity without changing the surrounding datapath. For example, FP16-to-FP32 accumulation expands one payload beat into two commands, each operating on a different portion of the input after conversion to FP32, while reusing the same FP32 accumulation hardware used for FP32 input (Table~\ref{tab:vector-lowering}). FP32 accumulation, in contrast, requires only one command per beat. Different operators and formats therefore change the generated command sequence, aggregate access, format conversion, and arithmetic selection rather than requiring different vector-processing paths.

\begin{figure}[t]
\centering
\includegraphics[width=\linewidth]{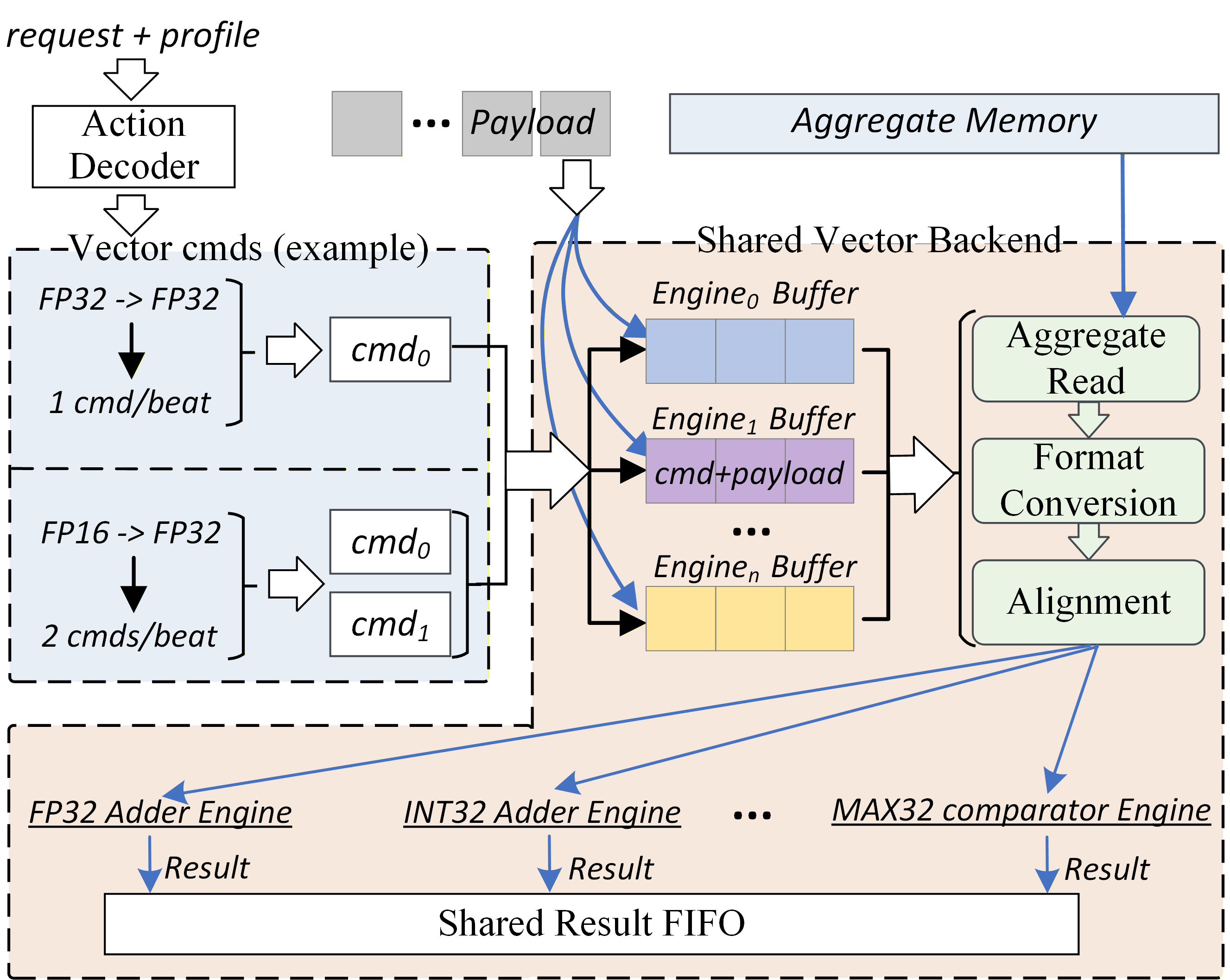}
\caption{Hierarchical vector execution in \sys. The figure shows the vector-processing organization within one processing unit. The action decoder lowers a resolved execution profile into one or more commands per payload beat. These commands determine aggregate access, format conversion, and arithmetic selection within a common vector execution backend.}
\label{fig:vector-exec}
\end{figure}

Once all commands of a contribution have been issued to the shared backend, \sys can admit commands from the next eligible contribution while earlier commands continue through execution. Commands from the same contribution preserve their generated order, and each command carries the execution configuration, aggregate destination, and contribution identity needed to associate its result with the correct collective context. This organization allows work from different eligible contributions to overlap while preserving command order within each contribution and keeping results associated with the correct collective context.

Taken together, the three features realize the three principles of \S\ref{sec:alice_principle}. Progress-directed execution isolates packet control from payload execution by determining what an arrival requires before any payload resource is engaged. Region-centric coordination keeps collective progress consistent with the aggregation-region state even when one logical transition spans several hardware operations, and defines the unit over which that consistency is maintained. Hierarchical vector execution keeps collective demands declarative: operators, formats, and precisions change the sequence of commands issued to a shared vector backend rather than the structure of the surrounding datapath.

\begin{table}[t]
\centering
\small
\vspace{2pt}
\setlength{\tabcolsep}{4pt}
\begin{tabular}{@{}cccc@{}}
\toprule
Operation & Input $\rightarrow$ Accumulator & cmds/beat & Exec. Primitive \\
\midrule
SUM     & INT32 $\rightarrow$ INT32 & 1 & INT adder \\
SUM     & FP32  $\rightarrow$ FP32  & 1 & FP adder \\
SUM     & FP16  $\rightarrow$ FP32  & 2 & FP adder\\
MIN/MAX & INT32 $\rightarrow$ INT32 & 1 & Comparator \\
\bottomrule
\end{tabular}
\vspace{-0.1cm}
\caption{Example execution in \sys with 32-bit operands.}
\label{tab:vector-lowering}
\end{table}

\section{Implementation}
\label{sec:implementation}

We implement \sys{} on a Xilinx UltraScale+ VU13P FPGA as a four-port 100~GbE switch prototype. \sys{} executes collective operations on a dedicated datapath, preserving the entire programmable RMT pipeline for conventional packet processing (\S\ref{sec:alice_architecture}).

\subsection{Switch Datapath Integration}
\label{sec:fpga-integration}

At ingress, a packet-level arbiter multiplexes the four CMAC receive streams onto a shared 512-bit, 250~MHz AXI-Stream datapath with a peak aggregate bandwidth of 128~Gb/s. A classifier directs conventional traffic to the RMT pipeline~\cite{wang2022menshen} and collective traffic
to \sys{}.

Our RMT pipeline comprises a programmable parser, five match-action stages, and a deparser~\cite{wang2022menshen}. Each stage extracts a configurable 128-bit key from the packet header vector (PHV), matches it against 16 masked entries, and executes the selected action using stateless and stateful ALUs.

On the collective path, \sys{} distributes contributions across two processing units based on PSN parity. For each active slot, \sys{} retains the header context and collective identity needed to reconstruct result packets. It merges results from both units in PSN order within each QP, and the two paths then converge at the shared output-port lookup and egress queues. Per-port rewriters update destination-specific header fields and recompute the IPv4 header checksum and RoCEv2 ICRC for collective packets while leaving conventional packets unchanged. A lightweight control bridge configures both the RMT pipeline and \sys{} at runtime.

\begin{figure}[t]
\centering
\includegraphics[width=\linewidth]{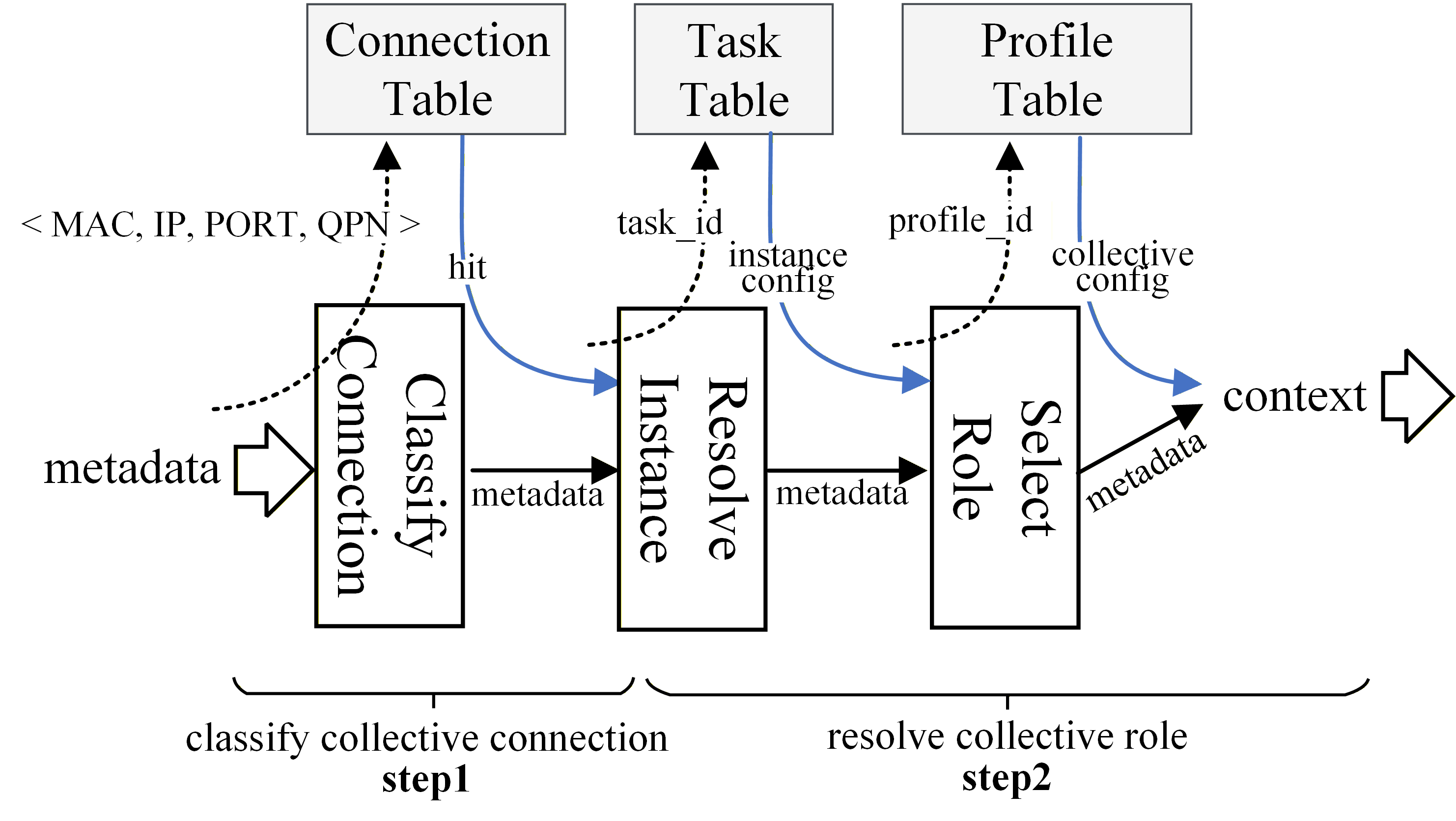}
\vspace{-0.8cm}
\caption{Collective context and base-role resolution in \sys. Connection classification identifies the configured collective flow, followed by task and profile lookups that resolve its instance configuration and base role.}
\label{fig:role}
\end{figure}

\subsection{Collective Processing Pipeline}
\label{sec:parallel}

\textit{Parallel region execution.} As shown in Figure~\ref{fig:impl_execution}, each processing unit contains its own region-state pipeline, aggregation memory, and vector backend. In our RoCEv2 mapping, PSN-parity dispatch keeps all contributions to a given region on the same unit while assigning successive regions to different units. This allows one unit to process contributions to region~$r+1$ while the other is still waiting for the final contribution to region~$r$. We instantiate two processing units to limit hardware replication (\S\ref{sec:eval-cost}). On the FPGA prototype, this configuration already achieves 99.2\% of the shared datapath's maximum payload throughput for AllReduce with 1~KB payloads (\S\ref{sec:eval-e2e}).

\noindent\textit{Collective context resolution.}
Within each processing unit, a connection lookup maps packet metadata to a task entry that identifies the collective instance and execution profile. A profile lookup then supplies the configuration used to select the packet's base role (Figure~\ref{fig:role}). The resolved context accompanies the metadata to the region controller, which combines the base role with the target region's current state to determine the effective action.

\textit{Pipelined state updates.} The region controller implements the coordination mechanism of Figure~\ref{fig:region-coordination} as a pipelined state engine over a fixed set of slots. Each slot tracks the generation and contribution state of an active region. When two workers contribute to the same region in quick succession, the first update may still be in flight when the controller processes the second request. By combining stored slot state with newer resolved updates forwarded from the pipeline, the controller determines the next effective action before these updates reach memory. When a command depends on a pending update to an aggregate word, the aggregation datapath forwards the latest preceding result to the vector backend as soon as it becomes available. \sys{} commits a contribution only after its final aggregation update completes writeback.

\textit{Result ordering and reclamation.} The two processing units may complete regions out of order. The egress merger tracks the next expected PSN for each QP and releases a result only when its PSN matches the expected value. \sys{} distributes cumulative ACKs to both units for local state updates and merges their responses into a single reflected ACK. Per-unit buffering decouples ACK processing from result traffic. A slot advances to the next generation and becomes available for reuse only after all required workers acknowledge the completed result.

\subsection{Streaming Vector Execution}

\begin{figure}[t]
\centering
\includegraphics[width=\linewidth]{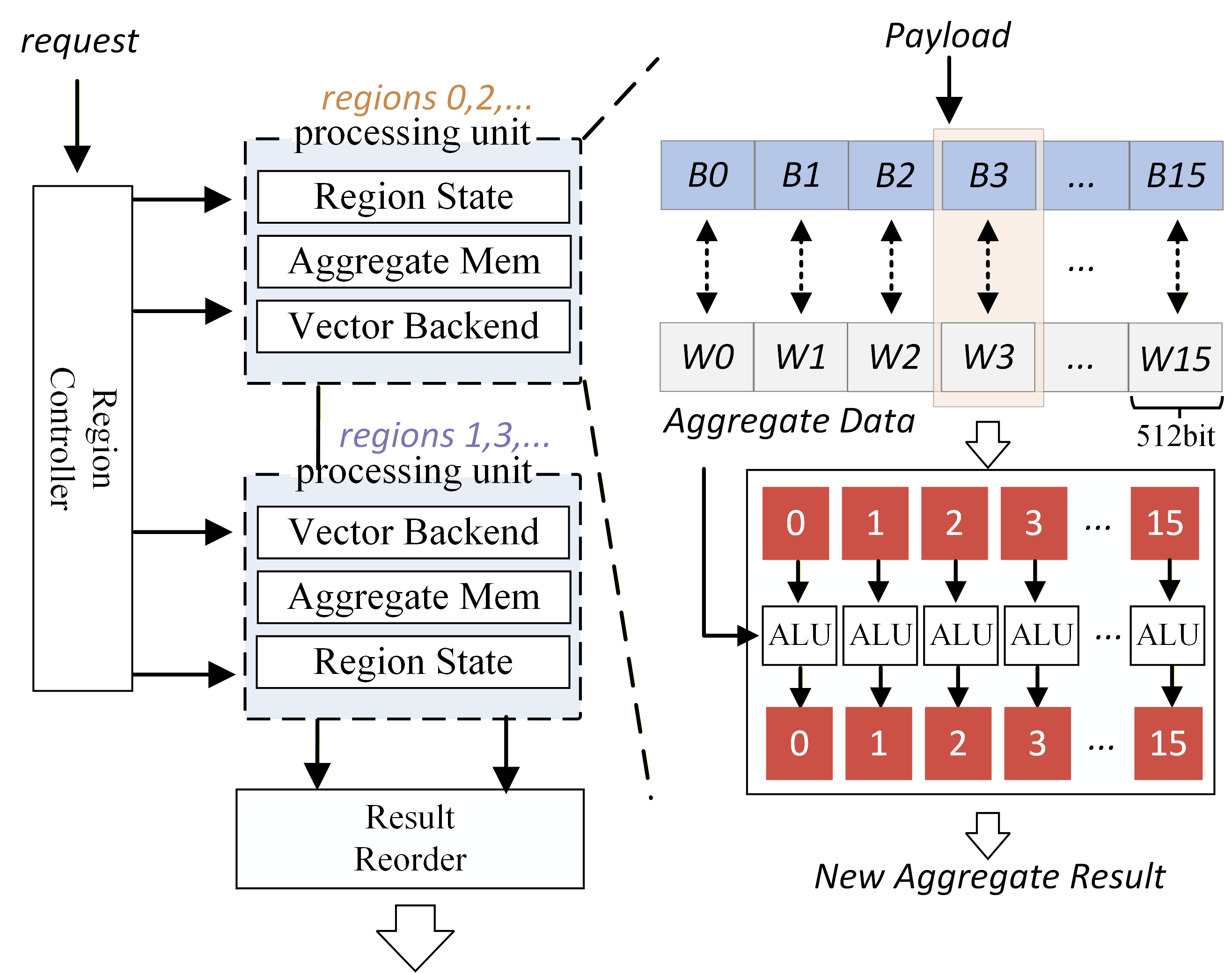}
\caption{FPGA implementation of region-parallel and streaming vector execution. Regions are distributed across replicated processing units; each unit maps 512-bit payload and aggregate words onto sixteen 32-bit SIMD lanes. Completed results are merged in per-QP PSN order.}
\label{fig:impl_execution}
\end{figure}

The vector commands generated by the hierarchical execution mechanism in \S\ref{sec:alice_feature} enter the streaming backend within each processing unit. At this point, collective semantics have already been lowered into commands; the backend performs operand preparation, execution, and aggregate writeback. Figure~\ref{fig:impl_execution} shows the corresponding physical word and lane mapping.

\textit{Streaming operand access.} Collective payloads and aggregate storage use the same 512b word width. For a contribution assigned to a region, the region base remains fixed while the payload beat index selects successive aggregate words. Thus, the same beat position from different ranks maps to the same aggregate word. Aggregate fetch and operand preparation are shared across execution engines: the backend reads the required aggregate operand, performs any necessary format conversion and alignment, and pairs it with the selected payload portion. Commands whose aggregate dependencies are not yet ready remain pending, while other eligible commands may proceed.

\textit{SIMD execution.} For INT32 and FP32, each 512b word contains sixteen 32-bit elements and is processed by sixteen parallel lanes. Each lane consumes one payload element and the corresponding aggregate element, and the sixteen results form one updated 512b aggregate word. FP16 SUM reuses the same FP32 lanes: the two commands generated for each 512b FP16 beat process two groups of sixteen elements after conversion to FP32.

\textit{Command overlap and writeback.} Each execution engine maintains a small command/payload buffer. Commands belonging to the same contribution are assigned to the same engine and preserve their execution and writeback order, while independent contributions may progress concurrently on different engines. Each command carries the region, contribution, and aggregate-word identity needed to associate its result with the correct state. Completed results are held locally under backpressure and arbitrated onto the shared aggregate-writeback path.

\subsection{Multi-Job Mapping}
\label{sec:multijob}
\sys supports multiple resident jobs---independently configured collective tasks---by statically partitioning the global slot space and aggregate memory. Each configured job is assigned a slot range and a corresponding memory range, while the execution hardware is shared across jobs. Successive collective instances reuse slots within the assigned range and are distinguished by their generation. Static partitioning keeps each job's storage independent of runtime configuration changes, at the cost of not reclaiming the range of an idle job.

Once a request is assigned to an aggregation region, the \textit{address mapper} derives its word address from the region base, payload position, and collective data layout. Reduction collectives map the same payload position from different workers to one shared accumulator location. Store-based collectives instead allocate separate locations according to the source worker and, when required, the destination worker. \textit{AllGather} therefore assigns each worker a distinct partition within the region, while \textit{All-to-All} further selects the corresponding source-destination slice.

The resulting memory use follows the same distinction. A reduction maintains one shared accumulator for each payload position rather than storing a complete copy for every worker. Store-based collectives, in contrast, retain worker-specific payload data. The accumulator representation can also change the amount of internal storage required; FP16 SUM, for example, stores its partial aggregates as FP32 words even though its input and output payloads use FP16.

\begin{figure*}[t]
\centering
\includegraphics[width=\linewidth]{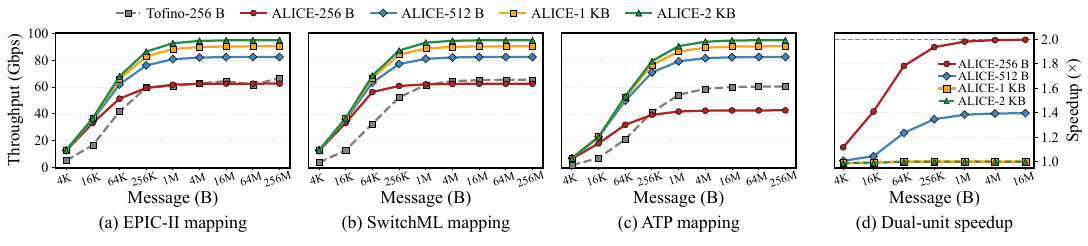}
\vspace{-0.8cm}
\caption{Collective performance and the speedup of parallel region execution. (a)-(c) compare the throughput of \sys{} with that of Tofino across message sizes under the EPIC-II, SwitchML, and ATP mappings, respectively. (d) shows the throughput speedup from using two processing units (\S\ref{sec:parallel}) over a single-unit baseline with the same aggregate-state capacity.
}
\label{fig:message_size}
\end{figure*}

\section{Evaluation}
\label{sec:evaluation}

We evaluate \sys{} using an FPGA prototype and RTL simulation, alongside ASIC synthesis and physical design (\S\ref{sec:eval-setup}). We first examine throughput, scaling, and parallel-region gains across INA mappings (\S\ref{sec:eval-e2e}--\S\ref{sec:eval-scaling}), and then broaden to diverse collective operations and numeric formats, as well as command-level overlap (\S\ref{sec:eval-generality}). Moving beyond isolated collectives, we characterize coexistence with conventional traffic (\S\ref{sec:eval-coexistence}) and evaluate end-to-end LLM training speedups (\S\ref{sec:eval-application}). Finally, we analyze hardware cost and scalability to multi-terabit switches (\S\ref{sec:eval-cost}--\S\ref{sec:eval-asic}).

\subsection{Experimental Setup}
\label{sec:eval-setup}

\textit{Evaluation platforms.} We measure end-to-end RoCEv2 performance on our VU13P-based \sys{} prototype~(\S\ref{sec:implementation}) using two servers equipped with four 100~GbE Mellanox ConnectX-5 NICs. The four ports provide 400~Gb/s of aggregate ingress bandwidth but share a 512-bit, 250~MHz datapath limited to 128~Gb/s. To evaluate \sys{} beyond this limit and compare with commercial programmable switches, we perform cycle-accurate RTL simulation of the 2048-bit datapath at an assumed clock frequency of 1~GHz~\cite{feng2024empower}. By default, two processing units~(\S\ref{sec:parallel}) serve eight workers over dedicated 100~Gb/s links with a one-way delay of $1\,\mu\mathrm{s}$. We quantify the area and timing of the same design using the ASAP7 7-nm flow~(\S\ref{sec:eval-asic}).

\noindent\textit{Workloads and metrics.} Our default workload is AllReduce with INT32 SUM. We measure collective completion time (CCT) from the synchronized start of transmission until the last result packet reaches its destination. Algorithm throughput is the per-worker message size in bits divided by CCT. For conventional and mixed traffic, we report delivered payload throughput. 

\noindent\textit{Hardware references.} We compare against testbed measurements from an Intel Tofino programmable switch for the SwitchML~\cite{sapio2021switchml}, ATP~\cite{lao2021atp}, and EPIC-II~\cite{yuan2026epic} mappings.

\subsection{Collective Performance}
\label{sec:eval-e2e}

\textit{Host-to-host performance.} On our FPGA prototype, we validate five AllReduce configurations (INT32/FP32/FP16 SUM, MIN, MAX), along with ReduceScatter, AllGather, Broadcast, and Uniform All-To-All. In end-to-end AllReduce experiments with 1~KB payloads, \sys{} achieves an aggregate payload throughput of 119.54~Gb/s across the four ports, reaching 99.23\% of the datapath's peak payload throughput of 120.47~Gb/s.

\noindent\textit{Performance with 256~B.} To evaluate \sys{} beyond the prototype's bandwidth limit, we use cycle-accurate RTL simulation to compare its per-worker throughput against Tofino testbed measurements under the EPIC-II~\cite{yuan2026epic}, SwitchML~\cite{sapio2021switchml}, and ATP mappings~\cite{lao2021atp}~(Figure~\ref{fig:message_size}(a)--(c)). We start with 256~B payloads to match the aggregation granularity of all three Tofino implementations, where larger payloads can require additional pipeline passes or recirculation~\cite{sapio2021switchml,lao2021atp}. For small messages (4--64~KB), \sys{} achieves higher throughput across all three mappings, though our simulations exclude host software and GPU memory-transfer overheads. As message size increases, throughput approaches steady state. At 256~MB, \sys{} achieves 62.54 and 62.44~Gb/s under EPIC-II and SwitchML, respectively (6.1\% and 4.5\% below the corresponding Tofino measurements), and 42.66~Gb/s under ATP compared with 60.4~Gb/s for the 7-to-1 Tofino configuration. These gaps stem from per-packet control overheads exposed by the high packet rate at 256~B. Under EPIC-II and SwitchML, cumulative ACK processing limits the ingress rate, while under ATP, coordinating the two processing units to preserve in-order delivery to the parameter server adds further per-packet overhead.

\noindent\textit{Performance with larger payloads.} \sys{} realizes the goodput benefits of larger aggregation payloads~\cite{yuan2026epic} without packet recirculation. Larger payloads reduce the number of packets per message, amortizing both protocol and per-packet control overheads. For 256~MB messages with 512~B payloads, \sys{}'s throughput reaches 82.3~Gb/s per worker across all three mappings, exceeding their respective 256~B Tofino measurements. With 2~KB payloads, throughput reaches 94.8~Gb/s (approaching the 94.84~Gb/s theoretical RoCEv2 goodput), delivering $1.42\times$, $1.45\times$, and $1.57\times$ the 256~B Tofino throughput for EPIC-II, SwitchML, and ATP, respectively.

\noindent\textit{Parallel region execution speedup.} Figure~\ref{fig:message_size}(d) shows the speedup of two processing units over a single unit~(\S\ref{sec:parallel}) under EPIC-II with fixed ingress bandwidth and usable aggregation capacity. With 256~B payloads, the speedup grows from $1.12\times$ at 4~KB to nearly $2\times$ at 16~MB as larger messages amortize fixed startup overheads. As payload size increases, the bottleneck shifts from packet processing to link bandwidth. For large messages, two units saturate the link with 512~B payloads ($1.40\times$ speedup), whereas a single unit suffices with 1~KB and 2~KB payloads.

\begin{figure}[t]
\centering
\includegraphics[width=\linewidth]{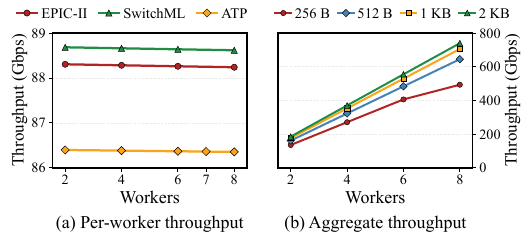}
\vspace{-0.8cm}
\caption{(a) Per-worker throughput across three mappings with 1~KB payloads. (b) Aggregate throughput across payload sizes under EPIC-II. Each worker contributes 1~MB.}
\label{fig:worker_scaling}
\end{figure}

\subsection{Scalability and Datapath Capacity}
\label{sec:eval-scaling}
\noindent\textit{Scaling with more workers.} Figure~\ref{fig:worker_scaling}(a) shows that with 1~KB payloads, all three mappings retain over 99.9\% of their per-worker throughput when scaling from two to eight workers. Figure~\ref{fig:worker_scaling}(b) examines aggregate throughput under EPIC-II across payload sizes. For payloads of 512~B or larger, aggregate throughput nearly quadruples, reaching 740.44~Gb/s at 2~KB. With 256~B payloads, throughput scales almost linearly through six workers but reaches only $3.64\times$ the two-worker throughput at eight workers. At this point, we observe sustained backpressure on all eight ingress ports. Larger payloads reduce packet-processing demand on the shared datapath, avoiding ingress stalls and enabling near-linear scaling.

\begin{figure}[t]
\centering
\includegraphics[width=\linewidth]{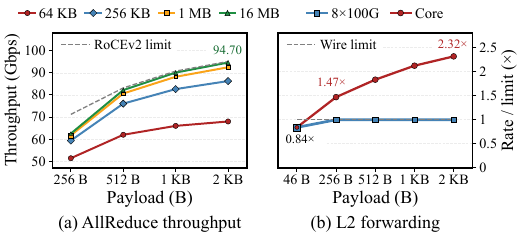}
\vspace{-0.8cm}
\caption{(a)~Per-worker EPIC-II AllReduce throughput (eight workers). (b)~Normalized L2 goodput with ($8\times100$G) and without (Core) MAC pacing.}
\label{fig:payload_scaling}
\end{figure}

\noindent\textit{Payload scaling.} Under eight-worker EPIC-II (Figure~\ref{fig:payload_scaling}(a)), increasing the payload from 256~B to 2~KB raises per-worker throughput from 62.49 to 94.70~Gb/s for 16~MB messages. For payloads of 512~B and above, 16~MB transfers achieve 98.85--99.48\% of the theoretical RoCEv2 goodput.

\noindent\textit{Impact on conventional traffic.} With no active collectives, integrating INA adds no forwarding latency over the RMT pipeline. Across larger payloads (Figure~\ref{fig:payload_scaling}(b)), \sys{} sustains lossless line rate with MAC pacing, while the unpaced core substantially exceeds aggregate link capacity, confirming ample datapath headroom. Only for minimum-sized Ethernet frames does the shared pipeline become packet-rate bound, capping both configurations below line rate.

\subsection{Generality and Execution Efficiency}
\label{sec:eval-generality}

\begin{figure}[t]
\centering
\includegraphics[width=\linewidth]{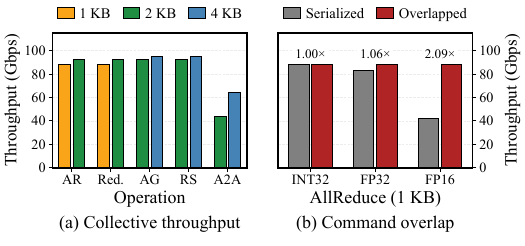}
\vspace{-0.8cm}
\caption{Collective operations and command-level overlap (eight workers, 1~MB per worker). (a)~Per-worker algorithm throughput across collectives. Payload size refers to the output for AllGather and the input for ReduceScatter. (b)~AllReduce SUM throughput with 1~KB payloads; labels show speedup over serialized execution.}
\label{fig:collective_overlap}
\end{figure}

\noindent\textit{Collective operations.} Across five collectives on the same datapath (Figure~\ref{fig:collective_overlap}(a)), \sys{} sustains 92.56--92.71~Gb/s per worker with 2~KB payloads across AllReduce, Reduce, AllGather, and ReduceScatter; at 4~KB, the latter two reach 94.95 and 95.12~Gb/s (Figure~\ref{fig:collective_overlap}(a)). Uniform All-to-All achieves lower throughput (43.96~Gb/s at 2~KB and 64.70~Gb/s at 4~KB) because it must assemble a distinct output for each destination.

\noindent\textit{Vector operations and numeric formats.} With 1~KB payloads, \sys{} delivers virtually identical AllReduce throughput (88.22--88.24~Gb/s) across INT32 (SUM, MAX, MIN), FP32 SUM, and FP16 SUM. Notably, FP16 SUM matches FP32 SUM despite requiring twice as many commands per packet for FP32 accumulation.

\noindent\textit{Command-level overlap.} Command-level overlap prevents multi-command operations from bottlenecking the datapath (Figure~\ref{fig:collective_overlap}(b)). Relative to serialized per-unit execution that waits for writeback between commands, overlapping up to five in-flight commands per PE has negligible impact on INT32 SUM and improves FP32 SUM by 5.9\%, but boosts FP16 SUM by $2.09\times$ (42.18 to 88.22~Gb/s), hiding the extra execution cost of FP32 accumulation.

\subsection{Mixed-Traffic Performance}
\label{sec:eval-coexistence}

\textit{Host-to-host performance.} On our four-port FPGA prototype, co-running RoCEv2 AllReduce with concurrent TCP traffic (20 and 40~Gb/s offered loads) sustains a median aggregate goodput of 114.34--114.89~Gb/s, utilizing up to 89.8\% of the shared datapath capacity.

\begin{figure}[t]
\centering
\includegraphics[width=\linewidth]{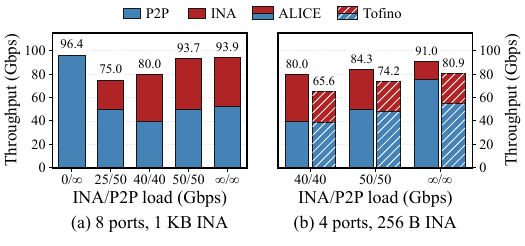}
\vspace{-0.8cm}
\caption{Per-port throughput under mixed INA and P2P traffic. P2P payloads are 1~KB, and $\infty$ denotes no rate cap.}

\label{fig:e8}
\end{figure}

\noindent\textit{Bandwidth sharing.} In our simulations, \sys{} sustains the full offered P2P rate while delivering 43.70~Gb/s of INA traffic per port at a 50/50~Gb/s offered load (Figure~\ref{fig:e8}(a)). Across the three rate-limited workloads, P2P traffic retains 99.90--99.99\% of its standalone throughput, while its P99 latency increases by 80--103~ns. With four ports and 256~B INA payloads (Figure~\ref{fig:e8}(b)), \sys{} outperforms the Tofino baseline by 12.6--22.0\% in combined throughput, driven by higher INA throughput under rate-limited loads and higher P2P throughput when P2P is unrestricted.

\subsection{End-to-End Training Performance}
\label{sec:eval-application}

We use SimAI~\cite{wang2025simai} to estimate training step time on eight GPUs connected by 100~GbE. Our workloads cover Llama~2 7B~\cite{touvron2023llama}, Llama~3 8B~\cite{grattafiori2024llama}, and Llama~3.2 3B~\cite{meta2024llama32}. 

\begin{figure}[t]
    \centering
    \includegraphics[width=\columnwidth]{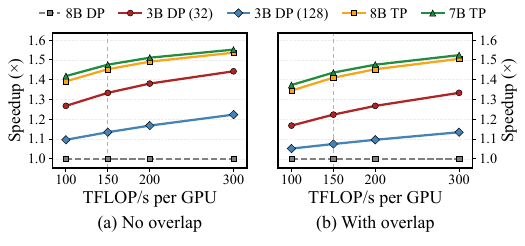}
    \vspace{-0.8cm}
    \caption{Training speedup over an ideal Ring baseline under (a)~no communication overlap and (b)~50\% overlap for DP and 25\% for TP. Dashed lines mark 150~TFLOP/s; parentheses show global batch size.}
    \label{fig:simai}
\end{figure}

\noindent\textit{Under tensor parallelism (TP)}, \sys{} achieves its largest gains: at 150~TFLOP/s per GPU, it accelerates Llama~2 7B and Llama~3 8B by $1.48\times$ and $1.45\times$, respectively, as AllReduce accounts for 79--81\% of baseline step time (Figure~\ref{fig:simai}(a)). Even with 25\% communication overlap, both workloads retain over $1.4\times$ speedup (Figure~\ref{fig:simai}(b)).

\noindent\textit{Under data parallelism (DP)}, increasing the global batch size from 32 to 128 quadruples computation while keeping gradient volume fixed, reducing Llama~3.2 3B speedup from $1.33\times$ to $1.14\times$. Conversely, faster GPUs amplify offloading benefits by increasing the relative cost of communication. Llama~3 8B with a distributed optimizer uses only ReduceScatter and AllGather, whose costs remain unchanged in our model.

\begin{table}[t]
  \centering
  \footnotesize
  \renewcommand{\arraystretch}{1.08}
  \setlength{\tabcolsep}{2pt}
  \begin{tabular*}{\columnwidth}
    {@{\extracolsep{\fill}}lccc@{}}
    \toprule
    Resource (capacity)
      & Full prototype
      & RMT
      & \sys{} \\
    \midrule
    LUTs~(1,728,000)
      & 313,412 (18.1\%)
      & 107,418 (6.2\%)
      & \textbf{175,719 (10.2\%)} \\
    FFs~(3,456,000)
      & 334,259 (9.7\%)
      & 79,288 (2.3\%)
      & \textbf{191,268 (5.5\%)} \\
    BRAM~(2,688)
      & 706 (26.3\%)
      & --
      & \textbf{270 (10.0\%)} \\
    URAM~(1,280)
      & 512 (40.0\%)
      & --
      & \textbf{512 (40.0\%)} \\
    \bottomrule
  \end{tabular*}
  \vspace{-0.3cm}
  \caption{Post-route resource utilization of the prototype.}
  \label{tab:resource}
\end{table}

\subsection{FPGA Resource Utilization}
\label{sec:eval-cost}

The complete four-port prototype meets timing at 250~MHz after routing, with the \sys{} datapath consuming 10.2\% of the VU13P's LUTs and 40.0\% of its URAM (Table~\ref{tab:resource}). Its two shared vector execution backends use only 1.9\% of LUTs and no DSP slices. By partitioning its 2,048 aggregation slots of 8~KB each across jobs (\S\ref{sec:multijob}), \sys{} trades off concurrent jobs against active regions per job without replicating the SIMD datapath.

\subsection{ASIC Cost, Timing, and Scaling}
\label{sec:eval-asic}

To assess the feasibility of integrating \sys{} into a programmable switch ASIC, we independently synthesize an RMT  architecture and its \sys{}-enabled counterpart using the OpenROAD flow~\cite{ajayi2019toward} with the ASAP7 7-nm predictive PDK~\cite{clark2016asap7}. Both designs use the same RTL implementation of the five-stage RMT architecture (\S\ref{sec:fpga-integration}). We configure both designs with eight 100~Gb/s ports and a 2048-bit datapath under identical 1~GHz timing constraints.

\textit{Area overhead.} Integrating \sys{} into our five-stage RMT datapath adds 17.3~mm$^2$ of mapped area (Table~\ref{tab:asic-fullchip}).  SRAM accounts for 93.8\% of this increase, including 86.2\% for aggregation state alone, whereas SIMD logic across both processing units contributes just 0.6\%. The 512 aggregation slots provide 4~MB of usable storage, supporting 16 concurrent eight-worker jobs with 32 active regions each. By sharing the SIMD datapath across jobs, \sys{} makes storage capacity the primary determinant of area overhead. Holding this capacity and standard-cell area fixed, the projected incremental area drops to 7.25 and 2.92~mm$^2$ at SRAM densities of 6 and 20~Mb/mm$^2$, respectively. For context, forwarding pipelines occupy roughly 30\% of a commercial switch ASIC's die area, with SRAM and TCAM accounting for a substantial fraction~\cite{agrawal2020intel}.

\begin{table}[t]
  \centering
  \footnotesize
  \renewcommand{\arraystretch}{1.08}
  \setlength{\tabcolsep}{2pt}

  \begin{tabular*}{\columnwidth}
    {@{\extracolsep{\fill}}lrrrr@{}}
    \toprule
    Component
      & RMT
      & \sys{}
      & Added area
      & Share \\
    \midrule
    Aggregation SRAM
      & -- & 14.922 & 14.922 & 86.2\% \\
    Other SRAM
      & 1.320 & 2.629 & 1.309 & 7.6\% \\
    SIMD logic
      & -- & 0.098 & 0.098 & 0.6\% \\
    Other standard cells
      & 0.344 & 1.317 & 0.973 & 5.6\% \\
    \midrule
    Total
      & 1.664
      & 18.966
      & 17.302
      & 100.0\% \\
    \midrule
  \end{tabular*}\par
  \vspace{2pt}
  \nointerlineskip

  \begin{tabular*}{\columnwidth}
    {@{\extracolsep{\fill}}lrrrr@{}}
    Design
      & SRAM macros
      & Std. cells (M)
      & Setup (ps)
      & Hold (ps) \\
    \midrule
    RMT
      & 2,011 & 3.05 & $+13.30$ & $+8.52$ \\
    \sys{}
      & 3,887 & 12.40 & $+14.23$ & $+8.02$ \\
    \bottomrule
  \end{tabular*}
  \vspace{-0.3cm}
  \caption{Mapped datapath area (mm$^2$), instance counts, and worst pre-layout slack at 1~GHz (ASAP7, TT). \textit{Share} is each component's fraction of the total area added over RMT.}
  \label{tab:asic-fullchip}
\end{table}

\textit{Timing feasibility.} In pre-layout static timing analysis at 1~GHz (TT), the \sys{}-enabled datapath maintains positive setup and hold slack comparable to the RMT (Table~\ref{tab:asic-fullchip}). To evaluate interconnect delay on \sys{}'s wide compute path, we further perform block-level place-and-route and parasitic extraction on the 2048-bit SIMD execution backend, which closes timing at 1~GHz with worst setup/hold slack of $+22.01/+8.00$~ps.

\textit{Scaling to multi-terabit switches.} A single eight-port \sys{} pipeline (2048-bit, 1~GHz) achieves 92.6\% of its 800~Gb/s aggregate port bandwidth for AllReduce with 2~KB payloads. For 64~B frames, one-packet-per-cycle ingress caps packet rate at 1~Gpps. Scaling to 8 and 16 replicated pipelines provides 6.4 and 12.8~Tb/s of aggregate port capacity, respectively. Steering each region's traffic to a single pipeline keeps aggregation state local even when workers span multiple
pipelines. Linearly scaling per-pipeline incremental area yields 138.4 and 276.8~mm$^2$ with ASAP7 SRAM macros (23.4 and 46.8~mm$^2$ at 20~Mb/mm$^2$ density). These pipeline-only projections exclude cross-pipeline routing, scheduling, and shared buffering.

\section{Related Work}
\label{sec:related-work}
\vspace{-0.2cm}

\textbf{In-network aggregation data planes.} Existing INA data planes schedule packets as the unit of execution and do not treat collective execution progress as a first-class abstraction. SwitchML~\cite{sapio2021switchml} consumes all four physical pipelines and relies on packet recirculation; Trio~\cite{yang2022trio} serializes conflicting updates to the same aggregation state; ATP~\cite{lao2021atp} falls back to end hosts under contention; EPIC~\cite{yuan2026epic} decomposes data-plane modules yet remains centered on individual packet arrivals; and Turbo~\cite{wan2026turbo} propagates state within the RMT pipeline through ``rolling forward'' to bypass retroactive state access. These systems~\cite{yuan2026epic,gao2026fenix,jiang2026switch,pinge2026ccswitch,liu2023innetwork,liu2026hyna} demonstrate the feasibility of INA but inherit the per-packet execution model---precisely the problem that \sys's progress-directed collective execution (F1) targets.

\noindent \textbf{Programmable data-plane architectures.} A second line of work improves flexibility and state management in programmable data planes. RMT~\cite{wang2022menshen} is the baseline organization that \sys retains. OptimusPrime~\cite{chen2024optimusprime} switches between pipeline-stage and run-to-completion processors, and P4runpro~\cite{yang2024p4runpro} supports runtime recombination of atomic operations; both improve flexibility for general packet processing but do not target region-granular collective state transitions. \sys makes these distinctions explicit through its region controller and commit manager (F2), and it separates collective semantics from vector execution via declarative execution profiles and a shared vector backend (F3).

\noindent \textbf{Standardization of collective offload.} Industry standardization is now moving collective offload into production AI fabrics. The Ultra Ethernet Transport (UET) supports connectionless RDMA, packet spraying, and multiple delivery modes, including reliable unordered delivery~\cite{uec2026spec,hoefler2025ultra}. The Ultra Ethernet Consortium is also extending its specifications toward in-network collective operations~\cite{uec2025vision}. Huawei's UnifiedBus (UB) provides a unified memory-semantic interconnect and defines collective communication operations~\cite{ub2025base}. These efforts standardize wire-level collective semantics and transport mechanisms (such as load balancing, congestion control, and endpoint reliability) rather than the switch-internal execution architecture. \sys{} is therefore complementary: it leaves these mechanisms to the transport layer and updates shared region state based on per-packet collective context rather than arrival order. Its execution model extends naturally from ordered RoCEv2 in our prototype to unordered transports such as UET.

\noindent \textbf{Collective communication libraries.} Collective communication libraries such as NCCL, TACCL, and ForestColl operate above the network and optimize collective algorithms and scheduling~\cite{hu2025demystifying,shah2023taccl,zhao2026forestcoll}. ACCL+~\cite{he2024accl} takes a step further by moving collective offload into FPGA-based SmartNICs, enabling direct FPGA-to-FPGA communication. \sys is complementary to these systems, providing an execution substrate inside the switch that can reduce the communication exposed to such libraries.

\section{Conclusion}
\label{sec:conclusion}
\vspace{-0.2cm}

This paper presented \sys{}, a collective-centric data-plane architecture for in-network aggregation (INA) that decouples collective payload execution from the packet-processing pipeline. \sys{} retains packets as the units of arrival and control while organizing computation and state around aggregation regions. Our evaluation shows that this design supports diverse collectives, numeric formats, and INA mappings at high throughput without recirculation, while preserving conventional packet forwarding. A key takeaway is that collective throughput and concurrency impose distinct hardware demands. Separating these dimensions allows switch designers to provision execution resources for the target packet rate and per-packet compute, and to scale aggregation memory with the number and size of simultaneously active regions.

\bibliographystyle{plain}
\bibliography{sample}

\newpage\clearpage

\end{document}